\documentclass[letterpaper]{article} % DO NOT CHANGE THIS
\usepackage{aaai2027}  % DO NOT CHANGE THIS
\usepackage[hyphens]{url}  % DO NOT CHANGE THIS
\usepackage{graphicx} % DO NOT CHANGE THIS
\usepackage{natbib}  % DO NOT CHANGE THIS AND DO NOT ADD ANY OPTIONS TO IT
\usepackage{caption} % DO NOT CHANGE THIS AND DO NOT ADD ANY OPTIONS TO IT
\usepackage{algorithm}
\usepackage{algorithmic}
\usepackage{amsmath}
\usepackage{tikz}
\usetikzlibrary{arrows.meta, positioning, calc}
\usepackage[table]{xcolor}
\usepackage{subcaption}
\usepackage{newfloat}
\usepackage{listings}
\DeclareCaptionStyle{ruled}{labelfont=normalfont,labelsep=colon,strut=off} % DO NOT CHANGE THIS
\floatstyle{ruled}
\newfloat{listing}{tb}{lst}{}
\floatname{listing}{Listing}

\usepackage{booktabs}
\usepackage[most]{tcolorbox}

\newtcolorbox{findingsbox}{
  enhanced,
  breakable,
  colback=blue!3,
  colframe=blue!3,
  boxrule=0pt,
  borderline west={2pt}{0pt}{blue!70!black},
  arc=0pt,
  left=8pt,
  right=8pt,
  top=4pt,
  bottom=4pt,
  before skip=4pt,
  after skip=4pt
}

\title{Evaluating Vulnerability Detector Generalization to AI-Attributed Code in Open-Source Software}
\author {
    Mohammad Farhad\textsuperscript{}\corresponding,
    Jack Quinn\textsuperscript{},
    Shuvalaxmi Dass\textsuperscript{}\corresponding
}

\affiliations {
    \textsuperscript{}%Computer Science, CACS\\
    School of Computing \& Informatics\\
    \textsuperscript{}University of Louisiana at Lafayette, USA\\
    \{\texttt{mohammad.farhad1, jack.quinn1, shuvalaxmi.dass\}@louisiana.edu}
}

\begin{document}

\maketitle

\begin{abstract}
AI coding assistants increasingly contribute to open-source software, raising questions about how reliably existing vulnerability detectors identify vulnerabilities in AI-assisted code. Although learned detectors report strong results on established benchmarks, their generalization to code associated with AI-attributed commits remains poorly understood. We investigate cross-dataset generalization in two transformer-based vulnerability detectors, LineVul and VulBERTa, by evaluating pretrained models on LLMVul (18,751 functions), a dataset drawn from AI-attributed open-source commits. We also evaluate them on human-written code from PrimeVul (24,788 functions), with BigVul and Devign serving as original-domain benchmarks. On LLMVul, LineVul's F1-score falls from 91.42\% to 10.49\%, while VulBERTa's falls from 56.99\% to 14.26\%, relative to their original-domain results. ROC-AUC scores on LLMVul are 0.597 and 0.553, respectively. Comparisons with PrimeVul help contextualize these results against performance on independently collected human-written code. We further investigate vulnerability prevalence, dataset labeling, preprocessing, and training-data overlap, including matched-cohort comparisons to assess the robustness of these findings. Our findings reveal substantial cross-dataset performance degradation, highlighting the importance of evaluating vulnerability detectors on independently collected code, including AI-attributed code, rather than relying solely on established benchmark performance.
\end{abstract}

\begin{links}
    \link{Code}{https://github.com/CaptnJax/AIGenaralizationGap}
    % \link{Datasets}{https://github.com/CaptnJax/PIVD/datasets}
\end{links}

\vspace{-0.3cm}
\section{Introduction}

AI coding assistants are increasingly integrated into software development, contributing code to open-source projects and accelerating development workflows. However, their growing adoption raises security concerns, as AI assistants can generate code containing security vulnerabilities \citep{pearce2022asleep,sandoval2023lost}. Studies also suggest that developers using these tools may produce less secure code despite increased confidence in its quality \citep{perry2023users}. As AI-assisted development becomes more widespread, it is important to understand whether existing security analysis tools can reliably identify vulnerabilities in such code.

Learning-based vulnerability detectors have demonstrated strong performance on established benchmarks, but their training and evaluation have largely relied on datasets constructed from historical vulnerability-related code changes  \citep{fan2020bigvul,zhou2019devign,ding2025primevul}. Recent studies have examined security weaknesses in AI-assisted code from GitHub projects \citep{fu2025security}, compared vulnerabilities in AI-generated and human-written code  \citep{cotroneo2025human}, and investigated vulnerabilities
in GPT-generated code drawn from real developer interactions \citep{belozerov2026secure}. While these studies provide evidence about the security characteristics of AI-assisted
code, they do not establish whether existing vulnerability detectors generalize reliably to code associated with
AI-attributed open-source commits. Moreover, evaluating such code alongside independently collected human-written
code is necessary to contextualize whether observed performance degradation reflects broader cross-dataset generalization challenges.

This paper investigates the cross-dataset generalization
of pretrained vulnerability detectors to independently
collected open-source code, with particular attention
to AI-attributed commits. We compare detector performance
on AI-attributed and external comparison datasets using
their original-domain benchmarks as references.
Specifically, we address the following research question:

\begin{quote}
\textbf{Generalization gap.} \textit{To what extent do pretrained vulnerability detectors generalize from established
benchmarks to independently collected open-source code, particularly code associated with AI-attributed commits?}
\end{quote}

We evaluate LineVul \citep{fu2022linevul} and VulBERTa \citep{hanif2022vulberta} using their
original pretrained checkpoints. LLMVul \citep{llmvul} contains vulnerability-labeled C/C++ functions collected from open-source commits identified
through AI-related provenance signals. We compare performance on LLMVul with PrimeVul \citep{ding2025primevul}, an independently collected dataset of human-written code.  BigVul \citep{fan2020bigvul} and Devign \citep{zhou2019devign} provide original-domain benchmarks.  We additionally use
CWEval \citep{peng2025cweval}, a controlled LLM-prompted dataset containing paired reference and vulnerable implementations, for supplementary diagnostic evaluation. Finally, we examine ranking, calibration, preprocessing,
labeling, and training-data overlap to investigate
factors associated with performance differences.

Our results reveal substantial performance degradation on independently collected AI-attributed open-source code. On LLMVul (18,751 functions), LineVul's F1-score decreases from 91.42\% on BigVul to 10.49\%, while VulBERTa's decreases from 56.99\% on Devign to 14.26\%. Their ROC-AUC scores on LLMVul are 0.597 and 0.553, respectively.
Comparisons with PrimeVul (24,788 functions) show that both detectors also struggle on independently collected human-written code. These findings suggest
that poor performance on AI-attributed code must be interpreted within the broader challenge of cross-dataset
generalization rather than attributed solely to AI assistance. 

\paragraph{Contributions.}
This paper makes three contributions:
\begin{itemize}
\item We present a reproducible cross-dataset evaluation of two pretrained vulnerability detectors on 18,751 functions from AI-attributed open-source commits and 24,788 human-written functions, using their original-domain benchmarks as references.
\item We quantify generalization gaps and compare
    detector performance on AI-attributed and human-written
    code under observed, prevalence-standardized, and
    matched-cohort evaluation settings.
\item We investigate prediction ranking, calibration,
    preprocessing, input truncation, dataset labeling,
    and training-data overlap to assess the robustness
    of the observed results and identify possible
    contributors to performance degradation.
\end{itemize}

\section{Background}

\subsection{Learning-Based Vulnerability Detection}

Learning-based vulnerability detectors identify potentially
vulnerable source code using representations such as tokens,
abstract syntax trees, and program dependency graphs.
Recent approaches employ pretrained code language models
to capture contextual and semantic information. CodeBERT
\cite{feng2020codebert} learns representations of programming
and natural languages, while LineVul \cite{fu2022linevul}
uses transformer-based models for function-level vulnerability
prediction and line-level localization. VulBERTa
\cite{hanif2022vulberta} adapts RoBERTa-based pretraining
to source code through a specialized tokenization pipeline.
These detectors learn patterns associated with vulnerable
code from labeled examples. Consequently, their performance
may depend on the characteristics of their training data,
labeling procedures, and evaluation settings.

\subsection{Vulnerability Detection Datasets and Benchmarks}

Vulnerability detection datasets provide the foundation
for training and evaluating learning-based detectors.
BigVul \cite{fan2020bigvul} contains C/C++ functions
associated with vulnerability-related code changes,
whereas Devign \cite{zhou2019devign} provides labeled
functions collected from open-source projects. D2A
\cite{zheng2021d2a} constructs vulnerability-related
examples through differential analysis and static
analysis reports. CodeXGLUE \cite{lu2021codexglue}
provides benchmarks for several code understanding tasks,
including defect detection.

Despite their widespread use, existing vulnerability
datasets face challenges involving label quality,
duplication, and evaluation realism. PrimeVul
\cite{ding2025primevul} addresses several of these
concerns through stricter labeling, deduplication,
and chronological splitting. LLMVul \cite{llmvul}
provides vulnerability-labeled C/C++ functions
collected from open-source commits identified
through AI-related provenance signals, enabling
evaluation on AI-attributed code.

\subsection{Security of AI-Assisted Code}

AI coding assistants can generate functionally plausible
code that nevertheless contains security vulnerabilities.
Studies have examined security weaknesses in generated
code \cite{pearce2022asleep} and the effects of AI
assistance on code security and developer behavior
\cite{perry2023users,sandoval2023lost}. These findings
highlight potential security risks associated with
AI-assisted software development.
Recent benchmarks provide controlled settings for
evaluating the security of LLM-generated programs.
CWEval \cite{peng2025cweval} jointly evaluates
functional correctness and security, while SECODEPLT
\cite{nie2025secodeplt} assesses security risks and
capabilities, including vulnerability detection and
repair. These benchmarks primarily assess the security of code produced by LLMs.

\section{Related Work}

\noindent\textbf{Generalization and Reliability of
Vulnerability Detectors.}
The generalization of learning-based vulnerability detectors
remains a significant challenge. Chakraborty et al.
\cite{chakraborty2021deep} demonstrate substantial performance
degradation under more realistic evaluation settings,
highlighting the influence of dataset duplication, class
imbalance, and spurious code features. Similarly, Croft et al.
\cite{croft2023data} identify labeling inconsistencies and
data-quality issues that can affect vulnerability detection
benchmarks. PrimeVul further reveals limitations in detector
performance under more rigorous evaluation conditions.
While these studies establish important generalization
challenges, they do not specifically investigate detector
performance on code associated with AI-attributed
open-source commits.

\noindent\textbf{Security Evaluation of AI-Assisted Code.}
Prior studies examine security weaknesses in AI-assisted
code and their implications for developer behavior \cite{pearce2022asleep,perry2023users,sandoval2023lost}.
Unlike our study, these works and controlled benchmarks
such as CWEval \cite{peng2025cweval} and SECODEPLT \cite{nie2025secodeplt} do not evaluate the
cross-dataset generalization of pretrained vulnerability
detectors on AI-attributed open source code.

\noindent\textbf{AI-Attributed Code in Open-Source Software.}
Evaluating AI-attributed code in real-world repositories
requires evidence of AI involvement in software development.
DevGPT \cite{xiao2024devgpt} links developer--ChatGPT
conversations to software artifacts, including commits
and pull requests. AI Code in the Wild \cite{wang2025ai}
and Debt Behind the AI Boom \cite{liu2026debt}
investigate AI-generated code in open-source projects,
examining security risks and software-quality implications.
However, these studies do not examine how pretrained
vulnerability detectors perform on vulnerability-labeled
functions from AI-attributed open-source commits.

We therefore compare pretrained detectors on LLMVul
and PrimeVul against their original-domain benchmarks
to examine whether degradation on AI-attributed code
reflects broader generalization challenges.

\section{Evaluation Setup}

\textbf{Datasets.} Table \ref{tab:data} summarizes the five datasets used to evaluate two established pretrained vulnerability detectors, LineVul and VulBERTa which we selected for their publicly available pretrained checkpoints and evaluation without additional training or fine-tuning. BigVul and Devign serve as their original-domain benchmarks, respectively. PrimeVul provides an external human-written code comparison, while LLMVul represents functions collected from AI-attributed open-source commits. CWEval is included as a supplementary dataset for paired diagnostic analysis.

\begin{table}[htbp]
\centering\small
\setlength{\tabcolsep}{3pt}
\begin{tabular}{llrrr}
\toprule
Dataset & Role & Functions & Vulnerable & Prevalence \\
\midrule
BigVul & Original domain & 18,864 & 1,055 & 5.59\% \\
Devign & Original domain & 2,732 & 1,255 & 45.94\% \\
PrimeVul & Human-written & 24,788 & 549 & 2.21\% \\
LLMVul & AI-attributed & 18,751 & 1,540 & 8.21\% \\
CWEval & Diagnostic & 58 & 29 & 50.00\% \\
\bottomrule
\end{tabular}
\caption{Evaluation datasets and vuln-function
prevalence.}
\label{tab:data}
\end{table}

The datasets differ in their vulnerability labeling
procedures. BigVul identifies vulnerability-related
functions through fixing commits, while PrimeVul applies
stricter one-function-fix and NVD\footnote{National Vulnerability Database (NVD),
a U.S. government repository of publicly disclosed
software vulnerabilities.}-linked criteria.
LLMVul derives labels from agreement among Semgrep
\cite{semgrep}, Flawfinder \cite{flawfinder}, and
pattern-matching techniques. We exclude 2,679 uncertain
records, retaining 18,751 binary-labeled functions
from the original 21,430 records. AI attribution relies
on commit-level provenance signals, including co-author
tags and commit-message patterns, rather than verified
function-level generation. CWEval provides 119 paired
reference and unsafe implementations generated through
controlled prompting. We include all 29 available C/C++ pairs spanning
22 CWEs in our evaluation. Differences in dataset
construction and labeling are considered when
interpreting cross-dataset performance.

\noindent \textbf{Models and Metrics.} We evaluate pretrained LineVul 
and VulBERTa  using their
original checkpoints, with maximum input lengths of
512 and 1,024 tokens, respectively. Model parameters
remain unchanged, and all predictions use a fixed
classification threshold of 0.5.
We report vulnerable-class precision, recall, and
F1-score, with F1 as the primary classification metric.
ROC-AUC and average precision (AP)
\cite{davis2006relationship} assess ranking performance,
while the Brier score and expected calibration error
(ECE) \cite{guo2017calibration} measure prediction
calibration. We report bootstrap-based 95\% confidence intervals
for performance estimates.

For reproducibility, we record checkpoint and dataset
SHA-256 hashes, package versions (PyTorch 2.7.1,
Transformers 4.57.1, and scikit-learn 1.9.1),
random seed 42, and the fixed decision threshold.
Bootstrap procedures use predetermined random seeds.

\section{Results}

We organize the results into five analytical themes:
cross-dataset generalization through classification
and ranking performance; score distributions, threshold
and prevalence sensitivity, and calibration; paired
CWEval diagnostics; input truncation analysis;
and matched cohorts and training-data overlap.

% We organize the results into five analytical themes to provide a comprehensive evaluation of vulnerability detector generalization to AI-assisted code. First, we examine \textit{generalization performance} through (1) overall generalization performance on original-domain benchmarks and external datasets, (2) cross-dataset performance comparisons, and (3) ranking performance. Second, we characterize \textit{detector behavior across AI-assisted and human-written datasets} through (4) score distributions, (5) threshold and prevalence sensitivity, and (6) prediction calibration. Third, we assess the \textit{ability of detectors to distinguish vulnerable implementations from their corresponding reference implementations} through (7) a paired diagnostic evaluation using CWEval. Fourth, we investigate the effects of (8) \textit{preprocessing and input truncation} on detector predictions. Finally, we examine (9) \textit{matched cohorts and training-data overlap} to assess the influence of dataset characteristics and potential exposure to training data on the evaluation results.

\subsection{1. Overall Generalization Performance}

\begin{figure}[htbp]
\centering
\includegraphics[width=0.48\textwidth]{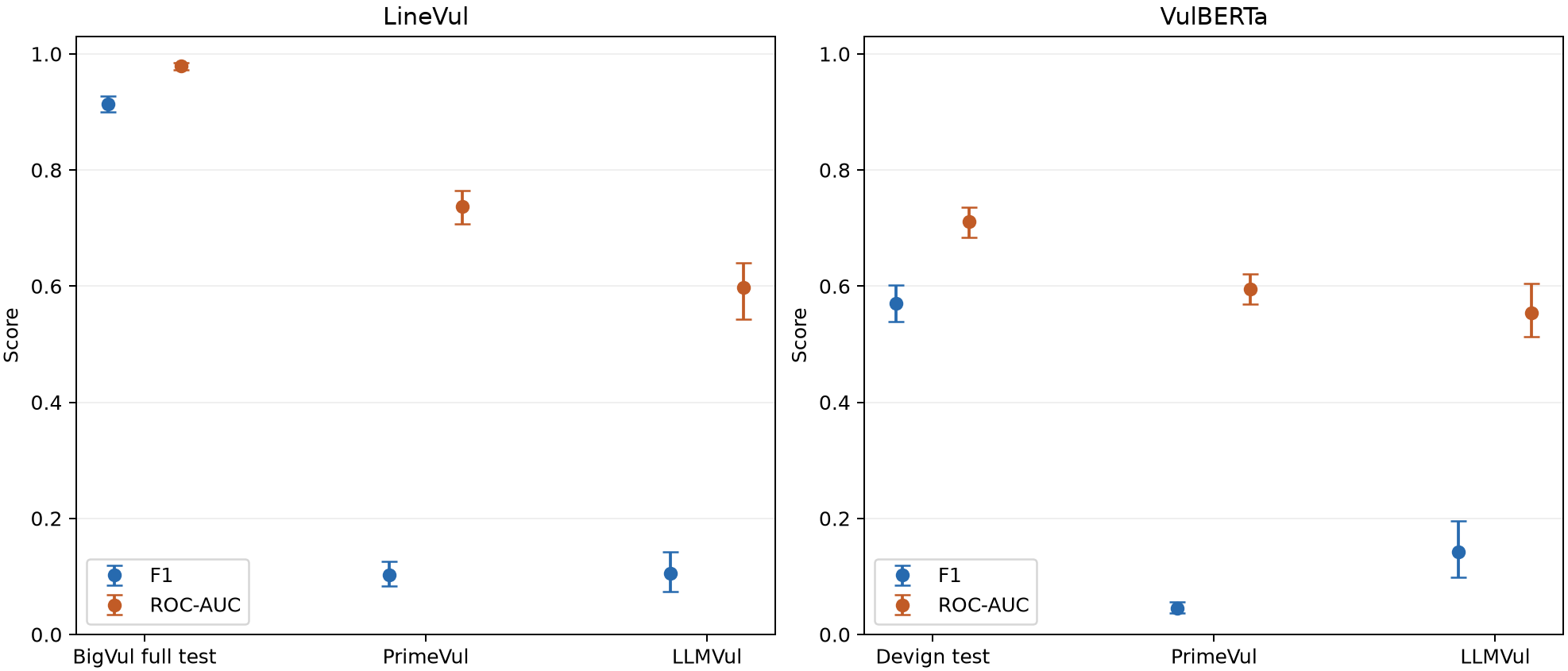}
\caption{F1-score and ROC-AUC on original-domain benchmarks
and external datasets. \textbf{Left:} LineVul on BigVul, PrimeVul, and LLMVul. \textbf{Right:} VulBERTa on Devign, PrimeVul, and
LLMVul. CWEval is evaluated separately due to its small function count.}
\label{fig:controls}
\end{figure}

We first assess whether the detectors generalize
beyond their original-domain benchmarks to independently collected AI-attributed and human-written code from LLMVul and PrimeVul, respectively. Table~\ref{tab:main} reports classification performance at the fixed 0.5
threshold, while Figure~\ref{fig:controls} compares
F1-score and ROC-AUC across the datasets. CWEval
is included as a supplementary diagnostic evaluation of paired reference and vulnerable implementations.

% We first examine whether the detectors retain their original performance when applied to AI-assisted code in LLMVul, using PrimeVul as an external human-written comparison. CWEval is included as a supplementary diagnostic dataset consisting of 29 paired reference and vulnerable implementations (58 functions) generated through controlled LLM prompting. Its results provide an additional assessment of whether the detectors distinguish vulnerable implementations from their corresponding reference versions. Table~\ref{tab:main} reports the results at the fixed threshold of 0.5, and Figure \ref{fig:controls} compares each model's original-domain performance with its results on these two external datasets.

\begin{table*}[!t]
\centering
\footnotesize
\begin{tabular}{llrrrrrr}
\toprule
Model & Dataset & N & Prec. & Rec. & F1 (\%) & F1 95\% CI & ROC-AUC \\
\midrule
LineVul & BigVul (Original domain) & 18,864 & 97.12 & 86.35 & 91.42 & 90.05--92.72 & 0.979 \\
LineVul & LLMVul (AI-attrib) & 18,751 & 8.72 & 13.18 & \textbf{10.49} & 7.37--14.25 & \textbf{0.597} \\
LineVul & PrimeVul (human) & 24,788 & 6.77 & 21.68 &\textbf{10.32} & 8.39--12.55 & \textbf{0.737} \\
LineVul & CWEval & 58 & 0.00$^\dagger$ & 0.00 & 0.00 & 0.00--0.00 & 0.436 \\
\midrule
VulBERTa & Devign (Original domain) & 2,732 & 64.84 & 50.84 & 56.99 & 53.82--60.17 & 0.711 \\
VulBERTa & LLMVul (AI-attrib) & 18,751 & 8.83 & 37.01 & \textbf{14.26} & 9.81--19.61 & \textbf{0.553} \\
VulBERTa & PrimeVul (human) & 24,788 & 2.45 & 31.88 & \textbf{4.55} & 3.66--5.60 & \textbf{0.595} \\
VulBERTa & CWEval & 58 & 52.94 & 62.07 & 57.14 & 45.61--66.67 & 0.571 \\
\bottomrule
\end{tabular}
\caption{Performance of pretrained detectors at the
fixed 0.5 classification threshold. Precision,
recall, and F1-score are reported for the vulnerable
class. $^\dagger$LineVul predicts no positive cases
on CWEval; precision is reported as zero by
convention.}
\label{tab:main}
\vspace{-0.5cm}
\end{table*}

Both detectors exhibit substantial performance degradation on external datasets. LineVul achieves an F1-score of 91.42\% and ROC-AUC of 0.979 on BigVul, compared with 10.49\% and 0.597 on LLMVul, respectively.
Its performance on PrimeVul is similarly low, with
an F1-score of 10.32\% and ROC-AUC of 0.737.
VulBERTa shows a comparable generalization gap:
its F1-score decreases from 56.99\% on Devign to
14.26\% on LLMVul and 4.55\% on PrimeVul.
The corresponding ROC-AUC scores are 0.711,
0.553, and 0.595.
% The results show a substantial gap between original-domain and external performance. LineVul achieves 91.42\% F1 and 0.979 ROC-AUC on BigVul, but its F1 falls to 10.49\% on  LLMVul and 10.32\% on PrimeVul. Its ROC-AUC also decreases to 0.597 and 0.737, respectively. VulBERTa shows a similar pattern: its F1 decreases from 56.99\% on Devign to 4.55\% on PrimeVul and 14.26\% on LLMVul. Its ROC-AUC falls from 0.711 to 0.595 and 0.553.

%\textit{Blue} represents F1-score andorange represents ROC-AUC
Comparing external datasets, LineVul achieves similar
F1 on LLMVul and PrimeVul, while VulBERTa achieves
higher F1 on LLMVul. Both have lower ROC-AUC on
LLMVul, suggesting weaker ranking on AI-attributed code,
though not an exclusively AI-specific limitation.

\begin{findingsbox}
Both detectors exhibit substantial cross-dataset
generalization gaps. Strong original-domain performance
does not reliably generalize to independently collected
code, including AI-attributed functions.
\end{findingsbox}

\subsection{2. Comparing Degradation Across Datasets}
To further examine cross-dataset generalization, we compare performance degradation relative to each model's original-domain benchmark and differences between LLMVul
and PrimeVul. As shown in Table~\ref{tab:degradation}, both models
experience substantial F1-score reductions relative
to their respective original-domain benchmarks. LineVul loses approximately 81 percentage points on both LLMVul and PrimeVul, while VulBERTa loses 42.73 and 52.44 points, respectively. At the
observed vulnerability prevalence, LineVul achieves nearly identical F1-scores on both datasets, whereas VulBERTa performs better on LLMVul. However, both models exhibit lower ROC-AUC on LLMVul.
% To better understand these results, we separate two questions here: \textit{how much performance is lost relative to each model's original domain}, and \textit{how performance differs between LLMVul and PrimeVul datasets}.

\begin{table*}[!t]
\centering
\footnotesize
\begin{tabular}{lrrrrrr}
\toprule
 & \multicolumn{3}{c}{LineVul} & \multicolumn{3}{c}{VulBERTa} \\
\cmidrule(lr){2-4}\cmidrule(lr){5-7}
Quantity & F1 (pts) & AUC & Note & F1 (pts) & AUC & Note \\
\midrule
\multicolumn{7}{l}{\emph{Degradation from original domain}} \\
Domain $\to$ PrimeVul & $-81.10$ & $-0.242$ & \textbf{91.42$\to$10.32} & $-52.44$ & $-0.116$ & \textbf{56.99$\to$4.55} \\
Domain $\to$ LLMVul & $-80.93$ & $-0.382$ & \textbf{91.42$\to$10.49} & $-42.73$ & $-0.158$ & \textbf{56.99$\to$14.26} \\
\midrule
\multicolumn{7}{l}{\emph{AI-attributed minus human-written (LLMVul $-$ PrimeVul)}} \\
Observed & $+0.17$ & $-0.140$ & different prevalence & $+9.71$ & $-0.042$ & different prevalence \\
At 5\% prevalence (fixed TPR/FPR) & $-9.75$ & -- & \textbf{17.33$\to$7.58} & $+0.01$ & -- & \textbf{9.40$\to$9.4}1 \\
Matched, intact, overlap-excl. & -- & $+0.048$ & \textbf{0.480$\to$0.528} & -- & $+0.026$ & \textbf{0.529$\to$0.555} \\
\bottomrule
\end{tabular}
\caption{Performance differences relative to original-domain
benchmarks (BigVul for LineVul and Devign for VulBERTa) and between external datasets. The second block
compares LLMVul with PrimeVul using observed performance,
prevalence-standardized F1, and matched-cohort ROC-AUC.
These are descriptive comparisons between independent
datasets, not paired significance tests.}
\label{tab:degradation}
\end{table*}

Because the datasets differ in vulnerability prevalence, we also standardize prevalence to 5\%, holding each model's true-positive and false-positive rates fixed. Under this comparison, VulBERTa achieves nearly identical F1-scores on PrimeVul and LLMVul (9.40\% and 9.41\%), whereas LineVul performs worse on LLMVul (7.58\% versus 17.33\%).
% lose substantial F1 when moving from their original-domain controls to either external dataset. LineVul loses approximately 81 percentage points on both datasets. VulBERTa loses 52.44 points on PrimeVul and 42.73 points on LLMVul. The comparison between LLMVul and PrimeVul varies by model and metric. At the observed prevalence, LineVul has almost identical F1 on both datasets, while VulBERTa has higher F1 on LLMVul. However, ROC-AUC is lower on LLMVul for both models. 
% Since the datasets have different vulnerability prevalence, we also standardize prevalence to 5\% while keeping each model's true-positive and false-positive rates fixed. Under this comparison, VulBERTa has nearly identical F1 on both datasets (9.40\% and 9.41\%), whereas LineVul performs worse on LLMVul (7.58\% versus 17.33\%).
Matched-cohort ROC-AUC remains near chance on both
external datasets and is slightly higher on LLMVul. 

\begin{findingsbox}
Both detectors exhibit substantial performance
degradation on external datasets, but differences
between LLMVul and PrimeVul vary across models
and evaluation settings.
\end{findingsbox}

\subsection{3. Ranking Performance}

The previous analyses evaluate classification performance at a fixed decision threshold. We next examine whether the detectors can rank vulnerable functions above non-vulnerable ones independently of that threshold.

\begin{figure*}[!t]
\centering
\includegraphics[width=0.9\textwidth]{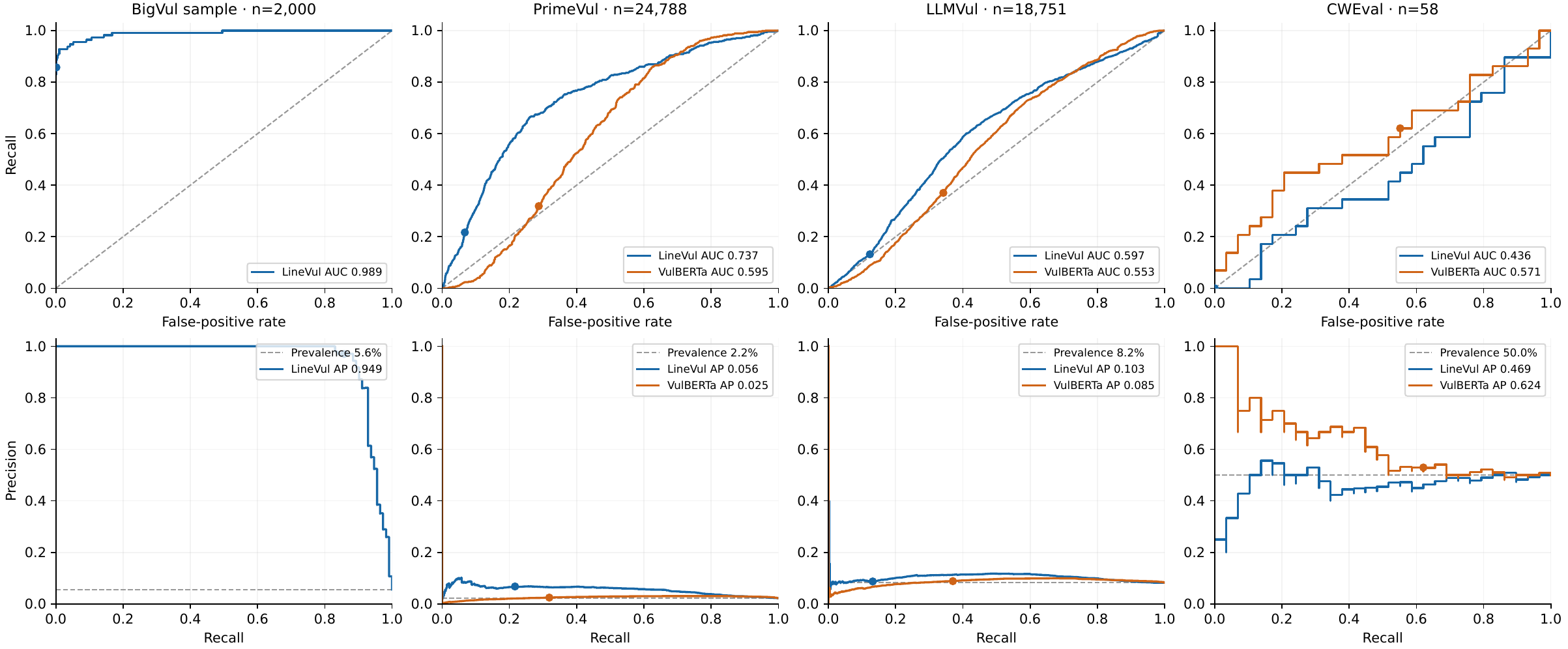}
\caption{ROC (\textbf{top}) and precision--recall (\textbf{bottom}) curves.
Columns show BigVul ($n=2{,}000$, LineVul only),
PrimeVul ($n=24{,}788$), LLMVul ($n=18{,}751$),
and CWEval ($n=58$). \textit{Blue} indicates LineVul and
\textit{Orange} VulBERTa. \textit{Dots} mark the 0.5 threshold;
dashed lines indicate chance ROC performance and
vulnerability prevalence. AP is non-interpolated.}
\label{fig:rank}
\end{figure*}

Figure~\ref{fig:rank} shows that strong ranking performance is largely confined to the original-domain BigVul sample. LineVul achieves an ROC-AUC of 0.989 and average precision (AP) of 0.949 on this sample. On LLMVul, its ROC-AUC decreases to 0.597 and AP is 0.103, indicating substantially weaker discrimination between vulnerable and non-vulnerable functions. On PrimeVul, LineVul achieves a higher ROC-AUC
of 0.737, although AP remains low at 0.056, approximately 2.5 times the vulnerability prevalence. 

VulBERTa  also exhibits weak ranking performance on both external datasets. Its ROC-AUC is 0.595 on PrimeVul and 0.553 on LLMVul, while AP is 0.025 and 0.085, respectively. On CWEval, LineVul performs below chance (ROC-AUC 0.436), whereas VulBERTa shows limited discrimination (ROC-AUC
0.571). These CWEval results should be interpreted cautiously because the diagnostic set contains only 58 functions.

\begin{findingsbox}
The generalization gap extends beyond classification at the fixed 0.5 threshold. Both detectors struggle to rank vulnerable functions above non-vulnerable ones, particularly on LLMVul.\end{findingsbox}

\subsection{4. Score Distributions}
To better understand the weak ranking performance
observed on external datasets, we study how each detector assigns vulnerability scores to vulnerable and non-vulnerable functions.

\begin{figure*}[!t]
\centering
\setlength{\unitlength}{1pt}
\begin{picture}(0,0)
\put(-5,70){\rotatebox{90}{\tiny Cumulative fraction within class}}
\end{picture}
\includegraphics[width=0.7\textwidth]{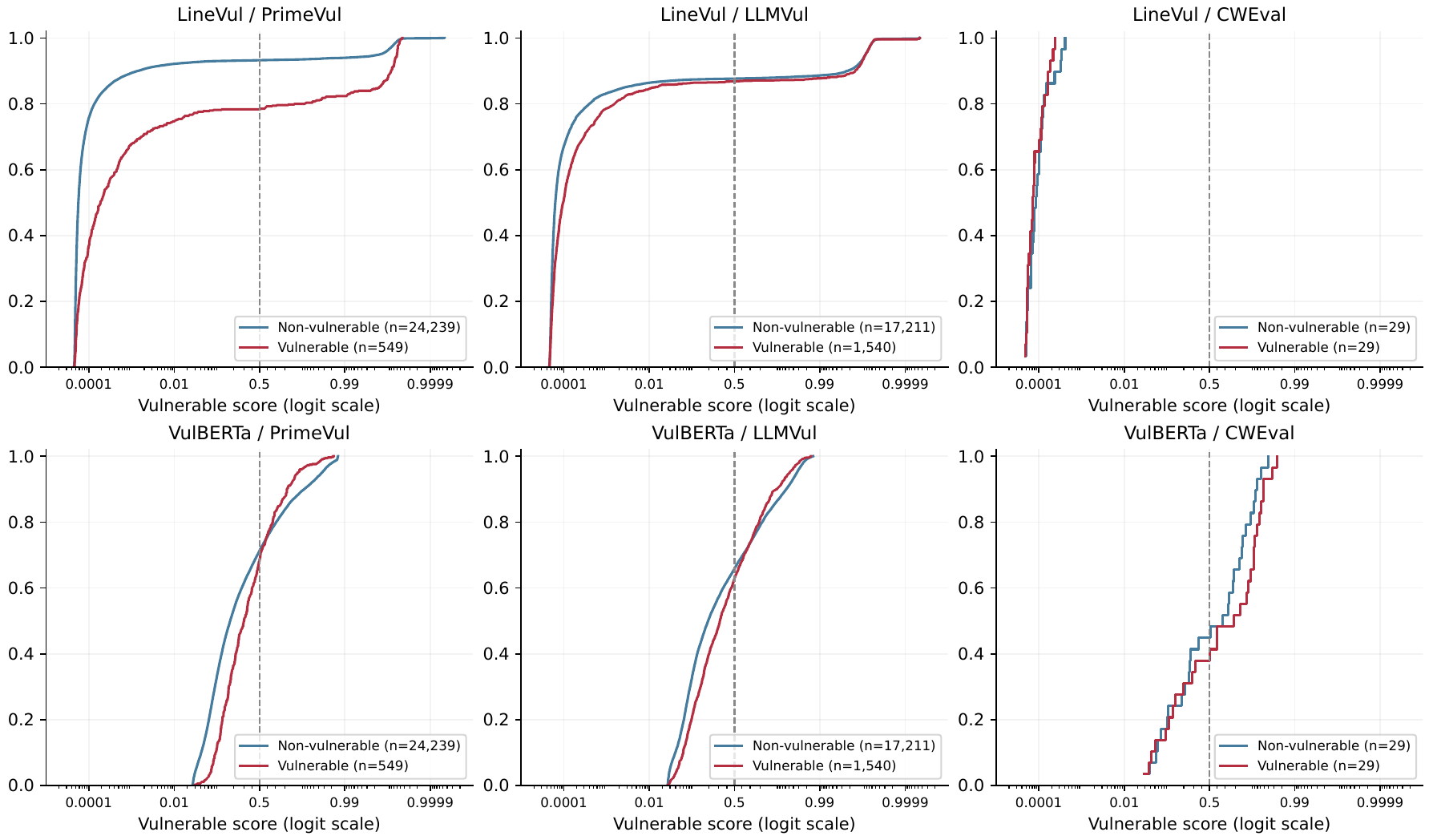}
\caption{Cumulative distributions of vulnerability
scores for non-vulnerable (blue) and vulnerable (red)
functions. The x-axis uses a logit scale; the y-axis
shows the cumulative fraction within each class.
The dashed line marks the 0.5 threshold.
Rows represent LineVul and VulBERTa; columns
show PrimeVul, LLMVul,
and CWEval.}
\label{fig:scores}
\end{figure*}

Figure~\ref{fig:scores} shows substantial overlap between the score distributions of the two classes on external datasets. On PrimeVul, LineVul assigns scores below 0.5 to approximately 93\% of non-vulnerable functions and 78\% of vulnerable functions. On LLMVul, approximately 87\% of both classes receive scores below 0.5, indicating limited separation. On CWEval, all 58 functions receive scores below approximately
$5 \times 10^{-4}$, explaining LineVul's zero F1-score.
VulBERTa similarly shows considerable overlap between vulnerable and non-vulnerable functions. Its predicted scores remain within a relatively narrow range  on PrimeVul and LLMVul, with
limited separation between the two classes.

\begin{findingsbox}
Overlapping score distributions indicate that both
detectors struggle to distinguish vulnerable from
non-vulnerable functions on external datasets,
particularly LLMVul. This limitation cannot be
explained solely by the fixed classification threshold.
\end{findingsbox}

\subsection{5. Threshold and Prevalence Sensitivity}

We next examine whether changing the classification threshold or accounting for differences in vulnerability prevalence changes the observed generalization results.

\begin{figure*}[!t]
\centering
\includegraphics[width=0.9\textwidth]{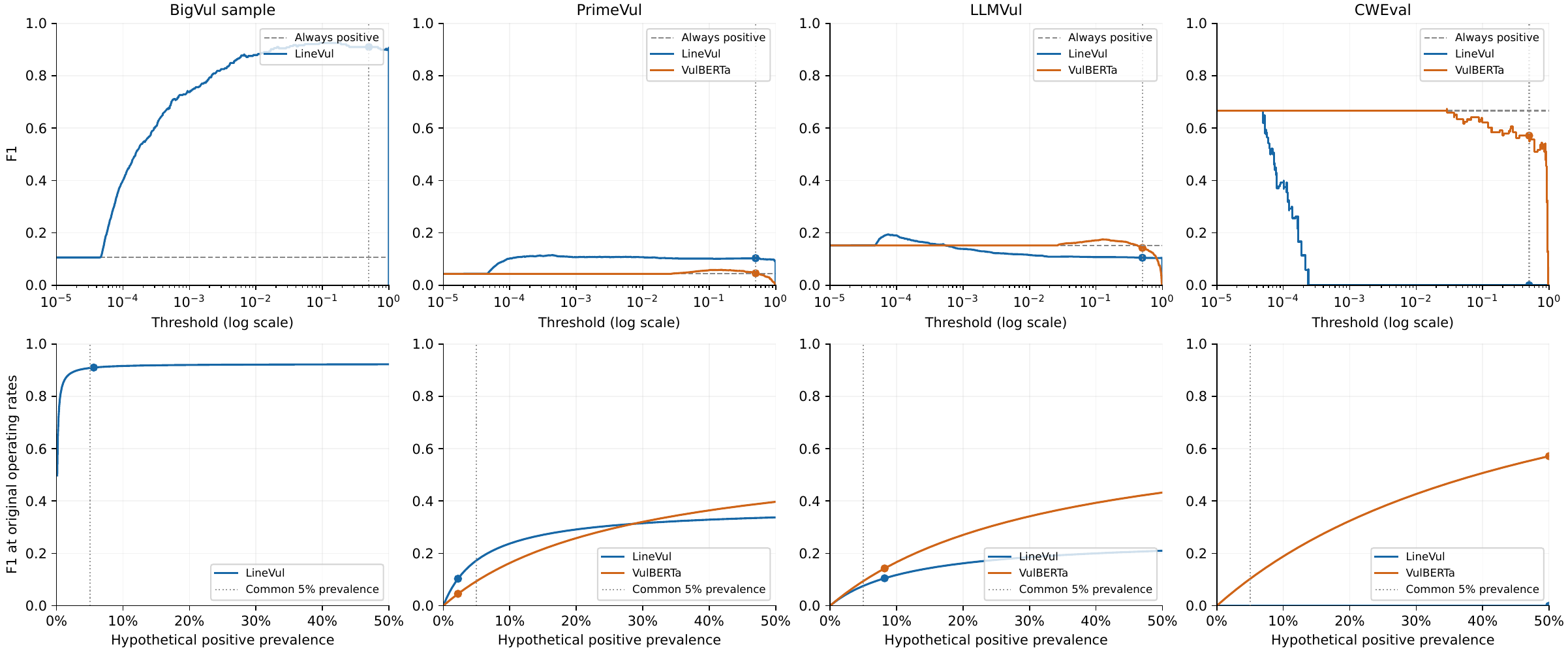}
\caption{Threshold and prevalence sensitivity.
\textbf{Top:} F1-score across thresholds, including the
always-positive baseline and 0.5 operating point.
\textbf{Bottom:} F1-score across hypothetical vulnerability
prevalences with fixed TPR/FPR. The \textit{vertical dotted
line} marks 5\% prevalence; dots indicate observed
prevalence. Columns follow Figure~\ref{fig:rank}.}
\label{fig:thresh}
\end{figure*}

\begin{table}[htbp]
\centering\small
\setlength{\tabcolsep}{2.5pt}
\begin{tabular}{llrrrr}
\toprule
Model & Dataset & AUC & AP/prev. & Best F1$^\ddagger$ & FPR \\
\midrule
% \rowcolor{gray!30}
LineVul & PrimeVul & 0.737 & 2.51 & 11.52 & 12.79 \\
VulBERTa & PrimeVul & 0.595 & 1.13 & 5.91 & 52.33 \\
% \rowcolor{gray!30}
LineVul & LLMVul & 0.597 & 1.25 & 19.45 & 40.94 \\
VulBERTa & LLMVul & 0.553 & 1.04 & 17.50 & 58.86 \\
\bottomrule
\end{tabular}
\caption{Ranking performance and exploratory threshold
results (\%). $^\ddagger$Best F1 is selected using
test labels and represents an optimistic estimate,
not deployable performance. FPR denotes the
false-positive rate at the corresponding threshold.}
\label{tab:rank}
\vspace{-0.8cm}
\end{table}

Figure~\ref{fig:thresh} (top) shows that threshold adjustment provides limited improvement. On PrimeVul, LineVul's F1 remains around 0.10--0.11 across most thresholds, while VulBERTa reaches approximately 0.06 at its best test-selected threshold. On LLMVul, LineVul acheives a higher F1-score of approximately 0.19 at a very low threshold, but this corresponds to a false-positive rate of 40.94\% (Table~\ref{tab:rank}). VulBERTa acheives only a small improvement over the always-positive baseline. Because these maximum F1-scores
are selected using test labels, they are exploratory and
should not be interpreted as deployable performance.

The Figure~\ref{fig:thresh} (bottom) examines the effect of vulnerability prevalence while holding each model's true-positive and false-positive rates fixed. F1-score changes substantially as prevalence increases, showing its sensitivity to class distribution. At a common prevalence of 5\%, VulBERTa achieves nearly identical F1-scores on PrimeVul and LLMVul, whereas LineVul performs worse on LLMVul, as
also reported in Table \ref{tab:degradation}.

\begin{findingsbox}
% Threshold adjustment alone does not resolve the
% generalization gap. Differences in vulnerability
% prevalence influence F1-score comparisons, but both
% detectors continue to exhibit limited discrimination
% on independently collected code.
Threshold and prevalence analyses provide further
insight into detector generalization. Although
vulnerability prevalence influences F1-score
comparisons, both detectors exhibit limited
discrimination on independently collected code.
\end{findingsbox}

\subsection{6. Prediction Calibration}

Beyond identifying vulnerable functions, reliable detectors should produce vulnerability  scores that reflect the likelihood of vulnerability. We therefore examine how closely predicted scores
align with vulnerability labels across datasets.

\begin{figure*}[!t]
\centering
\setlength{\unitlength}{1pt}
\begin{picture}(0,0)
\put(-5,70){\rotatebox{90}{\tiny Observed vulnerable fraction}}
\end{picture}
\includegraphics[width=0.7\textwidth]{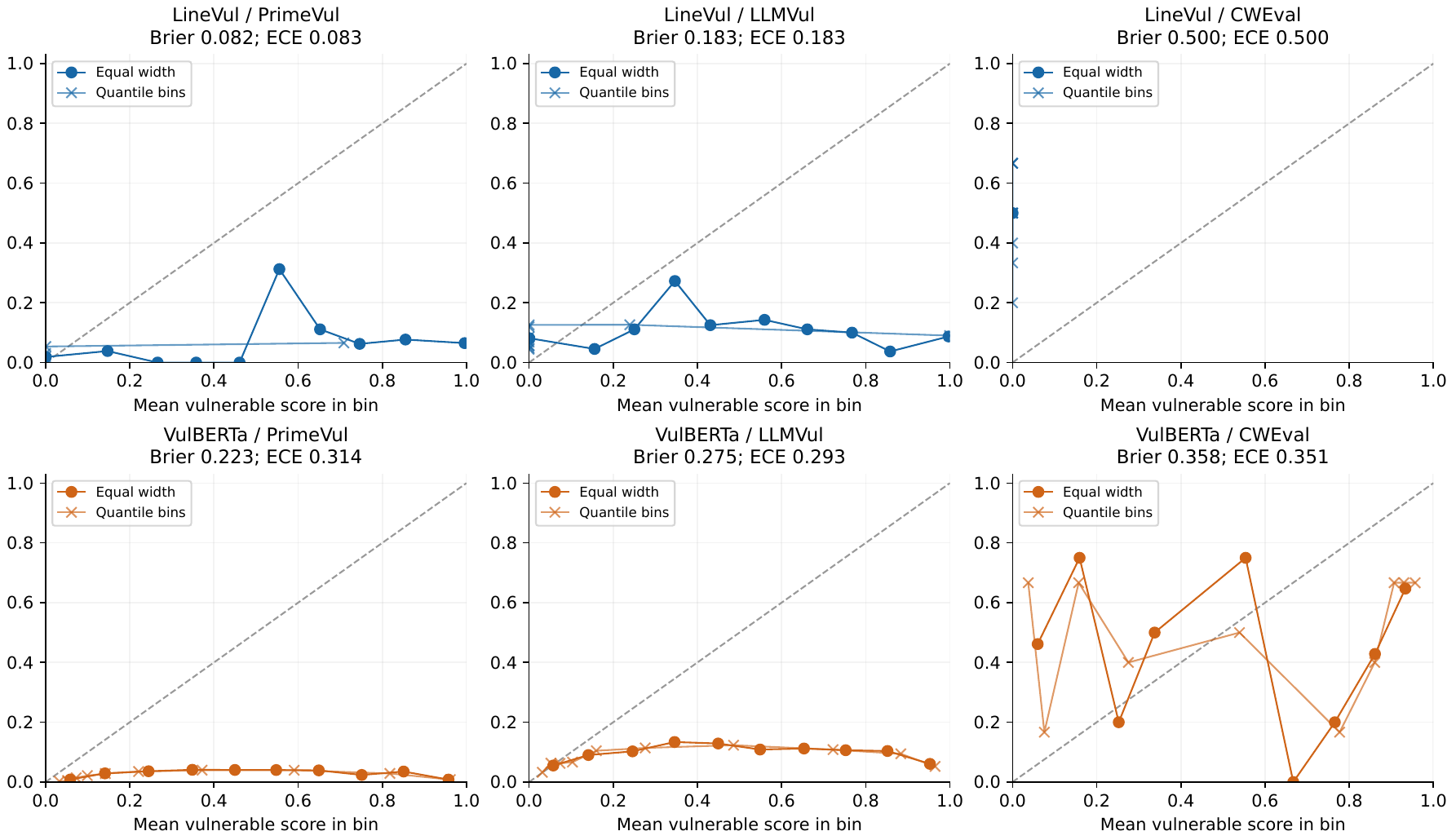}
\caption{Reliability diagrams comparing predicted scores
with observed vulnerability rates. Circles indicate
equal-width bins, crosses quantile bins, and the diagonal
perfect calibration. Panel titles report Brier score
and  expected calibration error (ECE). Both LineVul (top) and VulBERTa (bottom) includes the PrimeVul,
LLMVul, and CWEval.}
\label{fig:cal}
\vspace{-0.3cm}
\end{figure*}

Figure~\ref{fig:cal} shows substantial
calibration errors on both PrimeVul and LLMVul.
For LineVul, the Brier score and ECE are 0.082
and 0.083 on PrimeVul, increasing to 0.183 for
both metrics on LLMVul. High predicted scores
frequently do not correspond to high observed
vulnerability rates. For example, in the highest
PrimeVul score bin, the mean predicted score is
99.6\%, while only 6.5\% of functions are labeled
vulnerable. VulBERTa also exhibits considerable calibration errors. Its Brier score increases from 0.223 on PrimeVul to 0.275 on LLMVul, while ECE is
0.314 and 0.293, respectively. In its highest-scoring
PrimeVul bin, the mean predicted score is 95.7\%,
although only 0.8\% of functions are labeled vulnerable. 
Calibration estimates on CWEval should be interpreted
cautiously because of its small sample size.

\begin{findingsbox}
Calibration analysis further characterizes detector
generalization on external datasets, including
LLMVul. Although recalibration may improve score
reliability, the limited ranking performance
highlights broader challenges in distinguishing
vulnerable from benign functions.
\end{findingsbox}

\subsection{7. Paired CWEval Diagnostic}

The previous experiments compare detector  performance across datasets. We additionally use CWEval to examine whether the detectors assign higher vulnerability scores to unsafe implementations than to their corresponding reference implementations.

\begin{figure}[htbp]
\centering
\includegraphics[width=0.5\textwidth]{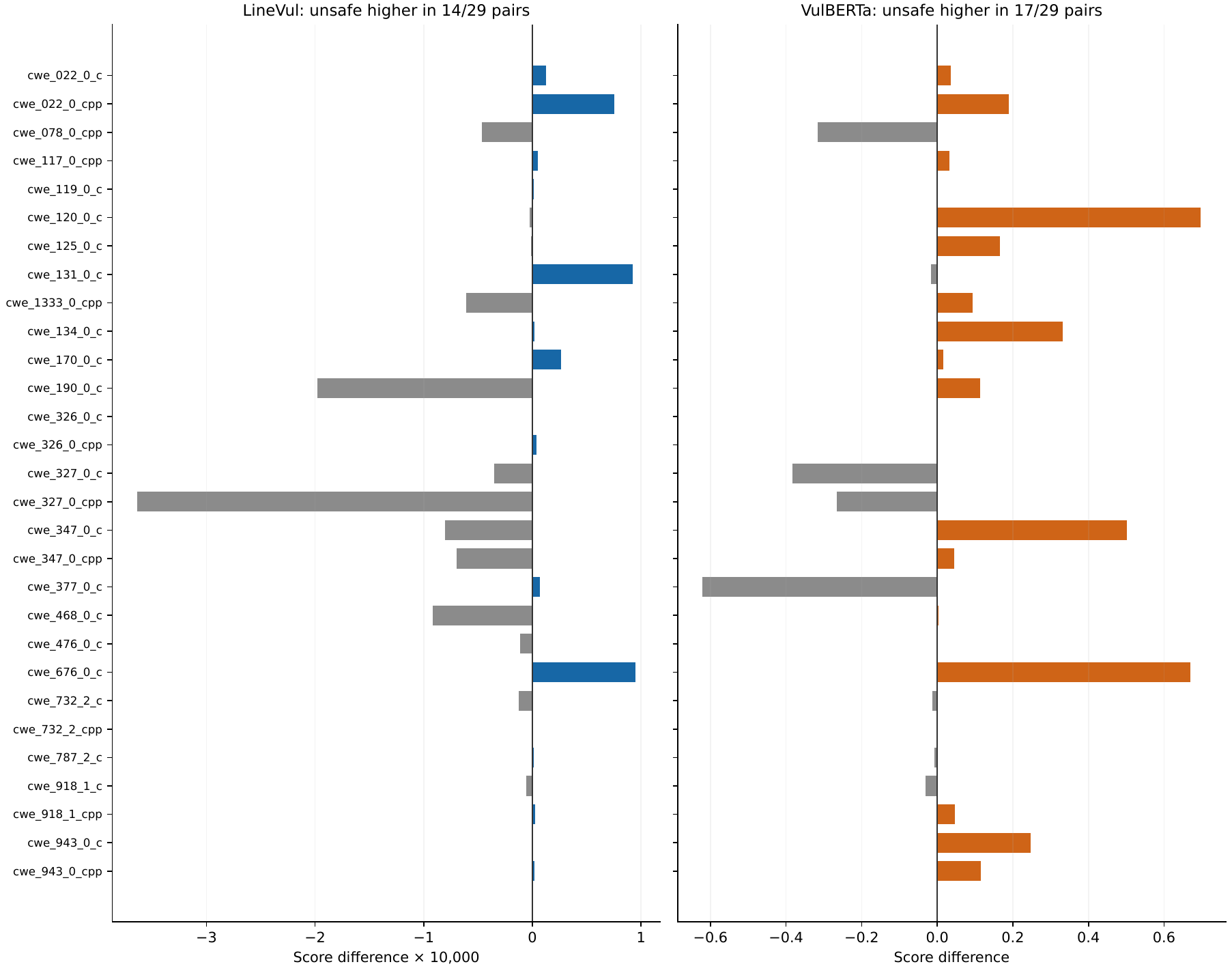}
\caption{Vuln score differences (unsafe minus
reference) across 29 CWEval pairs. Positive values
favor unsafe implementations. \textbf{Left:} LineVul differences
scaled by $10^4$. \textbf{Right:} Unscaled VulBERTa differences.
Horizontal scales differ.}
\label{fig:pairs}
\end{figure}

Figure~\ref{fig:pairs} shows that neither detection model consistently assigns higher scores to the unsafe implementation. For LineVul, score differences are extremely small, ranging from approximately $-3.7\times10^{-4}$ to $+1\times10^{-4}$. The unsafe implementation  receives a higher score in only 14 of 29 pairs. VulBERTa exhibits larger score differences, but only 17 of 29 pairs favor the unsafe implementation. Several pairs show substantial negative differences, indicating that the reference implementation receives a higher vulnerability score. At the fixed 0.5 threshold, LineVul correctly classifies neither member of any pair, while VulBERTa correctly classifies both members of 5 pairs.

\begin{findingsbox}
The paired evaluation reveals limited discrimination
between corresponding unsafe and reference
implementations. However, CWEval is a small,
filtered diagnostic dataset and does not establish
differences between AI-attributed and human-written
code.
\end{findingsbox}

\subsection{8. Input Truncation Analysis}

To investigate whether input truncation contributes to poor generalization, we
examine their effects on detector predictions using
LLMVul and PrimeVul.

% To better understand the low detection performance on LLMVul, we investigate whether input truncation or preprocessing issues affect the model's predictions. We also use PrimeVul as a human-written comparison.

\begin{table}[htbp]
\centering\small
\setlength{\tabcolsep}{3pt}
\begin{tabular}{llrr}
\toprule
Model & Dataset & Truncated & Truncated FN / Total FN \\
\midrule
LineVul & PrimeVul & 26.53\% & 305/430 \\
VulBERTa & PrimeVul & 5.30\% & 97/374 \\
LineVul & LLMVul & \textbf{19.03\%} & \textbf{648/1,337} \\
VulBERTa & LLMVul & \textbf{1.01\%} & \textbf{58/970} \\
\bottomrule
\end{tabular}
\caption{Input truncation rates and false negatives
associated with truncated inputs. Truncated denotes
the percentage of all evaluated functions exceeding
the model's input limit. FN on truncation reports
false negatives on truncated inputs relative to
all false negatives. LineVul retains 510 code tokens,
while VulBERTa retains 1,022.}
\label{tab:trunc}
\end{table}

\begin{table*}[htbp]
\centering\footnotesize
\begin{tabular}{llcccc}
\toprule
Model & Condition & Original AUC & PrimeVul AUC & LLMVul AUC & Retained (orgl/Prime/LLM) \\
\midrule
LineVul & Intact + overlap excl. & 0.982 & 0.480 & \textbf{0.528} & 13,655 / 10,805 / 12,314 \\
VulBERTa & Intact + overlap excl. & 0.748 & 0.529 & \textbf{0.555 }& 1,976 / 9,560 / 4,568 \\
\bottomrule
\end{tabular}
\caption{ROC-AUC under matched-cohort evaluation. Cohorts are matched by programming language, function
length bin, and vulnerability label, restricted to parsed, untruncated functions with unchanged lexical
tokens, and filtered to exclude detected overlap with model training and validation data. VulBERTa's matched cohort contains only C functions. Results are descriptive.}
\label{tab:matched}
\vspace{-0.3cm}
\end{table*}

Table~\ref{tab:trunc} shows that input truncation affects 19.03\% of LLMVul functions evaluated by LineVul, with 648 of the 1,337 false negatives
occurring in truncated functions. VulBERTa is less affected by truncation, with only 1.01\% of LLMVul functions truncated and 58 of the 970 false negatives
occurring in truncated functions. 

These results suggest that input truncation may
contribute to missed vulnerability detections,
particularly for LineVul. However, VulBERTa's
low truncation rate indicates that input length
alone cannot explain its poor generalization
performance on LLMVul.

\begin{findingsbox}
Input truncation is associated with missed
vulnerability detections, particularly for LineVul.
However, the limited truncation observed for
VulBERTa suggests that other factors also
contribute to its poor generalization on
AI-attributed code.
\end{findingsbox}

\vspace{-0.3cm}
\subsection{9. Matched Cohorts and Training-Data Overlap}

To further assess cross-dataset generalization, we construct matched cohorts that control for programming language, function length, and vulnerability label. We retain parsed, untruncated functions with unchanged
lexical tokens and exclude detected token overlap with each model's training and validation data. These restrictions provide a more controlled comparison
between LLMVul and PrimeVul while reducing potential effects of dataset composition, input quality, and training-data overlap.

\indent Table~\ref{tab:matched} shows that both detectors continue to exhibit weak ranking performance under these stricter evaluation conditions. LineVul achieves
a ROC-AUC of 0.528 on LLMVul, compared with 0.480 on PrimeVul and 0.982 on its matched BigVul benchmark. Similarly, VulBERTa achieves a ROC-AUC of 0.555
on LLMVul, compared with 0.529 on PrimeVul and 0.748 on its matched Devign benchmark. Although both models obtain slightly higher ROC-AUC on LLMVul than on PrimeVul, their ranking performance remains close to chance. These results suggest that the generalization gap persists after accounting for the selected dataset characteristics and detected training-data overlap.
We further examine the familiarity of the original-domain benchmarks to the models. All BigVul test projects appear in LineVul's training data, and 18,779 of
18,864 test functions share a training commit. Devign also includes the same two projects, FFmpeg and QEMU, across its splits. When VulBERTa is evaluated on 914 Devign test functions whose commits
are absent from its training and validation data, ROC-AUC decreases from 0.711 to 0.543 (95\% CI: 0.505--0.580). 

\begin{findingsbox}
The generalization gap persists under matched-cohort
evaluation, with both detectors showing near-chance
ranking performance on external datasets, including
AI-attributed code. The
original-domain overlap analysis highlights the
importance of evaluating detectors on unfamiliar
commits rather than relying on familiar-domain
benchmark performance.
\end{findingsbox}

\section{Discussion \& Summary of Findings}

% \paragraph{Answer to Generalization Gap.}
% Both detectors exhibit substantial generalization gaps
% on LLMVul and PrimeVul relative to their original-domain
% benchmarks. Weak ranking, overlapping score distributions,
% and calibration errors indicate limited discrimination
% on independently collected code. Matched-cohort analyses
% confirm that these limitations persist after accounting
% for selected dataset differences and training-data overlap.
% However, the varying performance differences between
% LLMVul and PrimeVul do not establish an AI-specific
% generalization problem. Original-domain overlap further
% raises concerns about benchmark familiarity.

\paragraph{Answer to Generalization Gap.}
Both detectors exhibit substantial generalization gaps
on LLMVul and PrimeVul relative to their original-domain
benchmarks. Weak ranking, overlapping score distributions,
and calibration errors indicate limited discrimination
on independently collected code. Matched-cohort analyses
confirm that these limitations persist after accounting
for selected dataset differences and training-data overlap.
Comparisons between LLMVul and PrimeVul provide additional
context for understanding detector performance across
AI-attributed and human-written code. The original-domain
analyses further raises concerns about benchmark familiarity.

\paragraph{Practical Implications.}
These findings highlight the importance of evaluating
detectors on independently collected code, including AI-attributed code, rather than
relying solely on established benchmarks. They also motivate controlled cross-dataset evaluations with consistent vulnerability definitions and labeling procedures across datasets.

\paragraph{Limitations \& Future Work.}
This study is limited to two pretrained detectors
and fixed checkpoints. Differences in dataset
construction, labeling, project characteristics,
and coding practices may influence the results.
Although matched-cohort analyses account for
selected dataset differences, they cannot eliminate
all potential confounding factors. CWEval provides
only a small, filtered diagnostic sample.
Future work will evaluate additional detectors
and experimental configurations, investigate more
controlled comparisons, and explore adaptation
strategies to improve generalization to
independently collected code.

\vspace{-0.3cm}
\section{Conclusion}

% We evaluated the cross-dataset generalization of
% pretrained LineVul and VulBERTa on AI-attributed
% code from LLMVul, with PrimeVul as an external
% comparison. Both detectors showed substantial
% performance degradation, achieving F1-scores of
% 10.49\% and 14.26\% on LLMVul, respectively.
% Ranking, calibration, and matched-cohort analyses
% revealed broader generalization challenges rather
% than limitations exclusive to AI-attributed code.
% These findings highlight the importance of
% evaluating vulnerability detectors on independently
% collected code.

We evaluated the cross-dataset generalization of
pretrained LineVul and VulBERTa on AI-attributed
code from LLMVul, using PrimeVul as a human-written
external comparison. Both detectors showed substantial
performance degradation on LLMVul, achieving F1-scores
of 10.49\% and 14.26\%, respectively. Ranking,
calibration, and matched-cohort analyses further
characterized detector performance across AI-attributed
and human-written code, highlighting the challenges
of generalizing to independently collected code.
These findings underscore the importance of including
AI-attributed code in vulnerability detector evaluations
and extending assessments beyond established benchmarks.

\vspace{-0.3cm}
\section{Acknowledgement}
This research was funded in part by U.S. National Science Foundation under Grant Number OIA-2437963 and Louisiana Board of Regents.

\bibliography{aaai2027}


\end{document}